\documentclass[%
reprint,
 amsmath,amssymb,
 aps,
]{revtex4-2}

\usepackage{subfigure}
\usepackage{float}
\usepackage{float}
\usepackage{slashed}
\usepackage{xcolor}
\usepackage{amsmath}
\usepackage{subcaption}
\usepackage[english]{babel}
\usepackage{tikz}
\usepackage{adjustbox}
\usepackage{rotating}
\usepackage{rotfloat}
\usepackage{verbatim}
\usepackage[utf8]{inputenc}
\usepackage{graphicx}% Include figure files
\usepackage{dcolumn}% Align table columns on decimal point
\usepackage{bm}% bold math
\usepackage[super]{nth}
\usepackage{lipsum}
\usepackage{hyperref}
\usepackage{xcolor}
\hypersetup{
  colorlinks   = true, %Colours links
  urlcolor     = red, %Colour for external hyperlinks
  linkcolor    = blue, %Colour of internal links
  citecolor   = blue %Colour of citations
}

\usepackage[compat=1.1.0]{tikz-feynman}

\usepackage{threeparttable}
\begin{document}

\preprint{APS/123-QED}
\title{Exploring the creation of new particles at the ILC within the framework of the Einstein-Cartan portal}

\author{S. Elgammal}
 \altaffiliation[sherif.elgammal@bue.edu.eg]{}%Lines break automatically or can be forced with \\
\affiliation{%
Centre for Theoretical Physics, The British University in Egypt, P.O. Box 43, El Sherouk City, Cairo 11837, Egypt.%\textbackslash\textbackslash
}%

%\collaboration{CLEO Collaboration}%\noaffiliation

\date{\today}% It is always \today, today,
             %  but any date may be explicitly specified

\begin{abstract}
{We investigate the phenomenology of the torsion field production with few-TeV masses within the framework of the Einstein-Cartan portal at the International Linear Collider (ILC). The torsion field can decay into pairs of dark matter particles, with one of the particles being sufficiently heavy to produce dark neutral gauge bosons ($A^{\prime}$). We conducted an analysis of events involving dimuons and missing energy from simulated electron-positron collisions at the International Linear Collider (ILC). This analysis focused on a center-of-mass energy of 500 GeV and an integrated luminosity of 4 ab$^{-1}$. The findings provide upper limits on the masses of $A^{\prime}$ particles and the corresponding coupling parameters in the absence of new physics.}

\end{abstract}

\maketitle

%\tableofcontents
%=================================================
%=================================================
\section{Introduction}
\label{sec:intro}
%=================================================
%=================================================

The Standard Model (SM) of particle physics has been thoroughly tested for over 50 years and consistently matches experimental results \cite{SMcource}. However, the SM is increasingly recognized as only a low-energy snapshot of more intricate theories that become significant at high energies, commonly grouped under the umbrella of Beyond the Standard Model (BSM) theories \cite{SMandBSM}.
A key motivation behind BSM physics is the pursuit of a unified theory that brings together the electromagnetic, weak, and strong interactions into a single Grand Unified Theory (GUT) \cite{Extra-Gauge-bosons}. Additionally, Super-Symmetry (SUSY) aims to include gravitational interactions, resulting in models that incorporate extra spatial dimensions. These BSM theories often suggest the presence of new dark particles at the TeV scale and beyond.
Such as the Randall-Sundrum model (RS) \cite{extra-dimension2}, which also predicts the existence of heavy Kaluza-Klein gravitons.

An alternative approach to the RS model can be examined through the Einstein-Cartan (EC) portal \cite{EC1, EC2, EC3, EC4, EC5, EC6}. In this framework, gravity is represented by the torsion field, which can interact with SM particles as well as fermions from the dark sector. This interaction provides a potential mechanism for generating dark sector particles and paves the way for investigating dark gauge bosons (A$^{\prime}$) linked to a $U(1)_{D}$ symmetry at the LHC \cite{R1}. In this model, the torsion mass is anticipated to fall within the TeV range, which could facilitate the production of A$^{\prime}$ particles, resulting in a significant boost and considerable missing energy ($E^{miss}$) arising from dark-sector fermions. 

The LHCb experiment has been actively searching for the dark photon ($A^{\prime}$) by investigating its decay into dimuons (i.e., $A^{\prime} \rightarrow \mu^{+} \mu^{-}$). As a result, the presence of the $A^{\prime}$ has been ruled out at the 90\% confidence level (C.L.) within specific mass ranges of the dimuon. The excluded mass regions are $214 < M_{A'} < 740$ MeV and $10.6 < M_{A'} < 30$ GeV \cite{LHCb-coll}.

The current bounds and future sensitivity projections in the $M_{A'}$ parameter space are detailed in \cite{experiments-coll}. This includes projections from several experiments such as DUNE, Belle II, LHCb, FASER and FASER2, HPS, NA62-Dump, LDMX, DarkQuest, APEX, Mu3e, DarkLight, FACET, REDTOP, MUonE, SHiP, an ILC beam dump experiment, and a muon beam dump experiment, which exclude A$^{\prime}$ masses between 0.01 and 20 GeV.

In addition, recent results by CMS have excluded di-lepton mass at a 95\% CL between 0.2 and 5.15 TeV \cite{zprimeCMS}; ATLAS has ruled out masses from 0.2 to 5.1 TeV \cite{zprimeATLAS} for the search for high-mass resonances in the di-lepton channel. Such heavy resonances could be due to 
Heavy neutral bosons, referred to as Z$^{\prime}$, play a significant role in numerous extensions of the SM. These bosons arise in various extended gauge theories, including grand unified theories (GUT) \cite{gaugeboson1} and left-right symmetric models (LRM) \cite{LR-symmetry11}. A prominent example is the sequential Standard Model (SSM), where the Z$^{\prime}$ boson has the same coupling as the Z boson in the SM \cite{Super-symmetry12}. Furthermore, extra-dimensional frameworks, such as the Randall-Sundrum model (RS) \cite{extra-dimension2}, also predict the existence of a heavy Kaluza-Klein graviton and a heavy torsion scalar \cite{R1}.

Numerous searches for dark matter (DM) have been conducted through the analysis of data collected from the CMS and ATLAS experiments during RUN II, focusing on investigating the production of a detectable object, labeled "$\text{X}$". This object interacts with the significant missing transverse energy ($E^{\text{miss}}_{T}$) that is often associated with dark matter particles. Such interactions produce a unique signature that can be characterized by the combination of $\text{X} + E^{\text{miss}}_{T}$ in the detector \cite{R38}.
This visible particle ($\text{X}$) might be a SM particle, like a Z boson \cite{monozCMS,monozATLAS}, W boson \cite{monowATLAS1,monowATLAS2}, jets \cite{monojetATLAS,monojetCMS}, a photon \cite{monophotonCMS,monophotonATLAS}, or even a SM Higgs boson \cite{monohiggsCMS,monohiggsATLAS}.

This paper presents an analysis of A$^{\prime}$ particles with masses ranging from 30 GeV up to 80 GeV, utilizing a simplified model grounded in the Einstein-Cartan portal \cite{R1}. 
The region from 80 to 200 GeV is excluded from our study due to the existence of the Z boson peak.
We focus on simulated electron-positron collisions at the International Linear Collider (ILC), set at a center-of-mass energy ($\sqrt{s}$) of 500 GeV and an integrated luminosity ($\mathcal{L}_{\mathrm{int}}$) of 4 ab$^{-1}$. Consistent with the ILC Snowmass Report \cite{ILCSnowmass}, our analysis incorporates electron beam polarization of 80\% and positron beam polarization of 30\%.

The initial phase of the ILC will function as a high-luminosity, high-precision electron-positron collider, focusing on electroweak processes, top quarks, and the Higgs boson \cite{ILC4}. Its adjustable energy levels and reduced QCD background noise make the ILC a vital research tool.

This paper is organized as follows: Section \ref{section:model} offers an overview of the Einstein-Cartan model. Section \ref{section:MCandDat} discusses the simulation techniques for signal and background samples. Section \ref{section:AnSelection} outlines our selection criteria and analysis strategy. Finally, Sections \ref{section:Results} and \ref{section:Summary} present our results and analysis summary.
%=================================================
%=================================================
\section{The simplified EC model}
\label{section:model}
%=================================================
%=================================================
%=================================================
%%%%%%%%%%%%% plots step-1 %%%%%%%%%%%%%%%%%%%%%%%%%%%%%%%
\begin{figure} [h!]
\centering
\resizebox*{6.0cm}{!}{\includegraphics{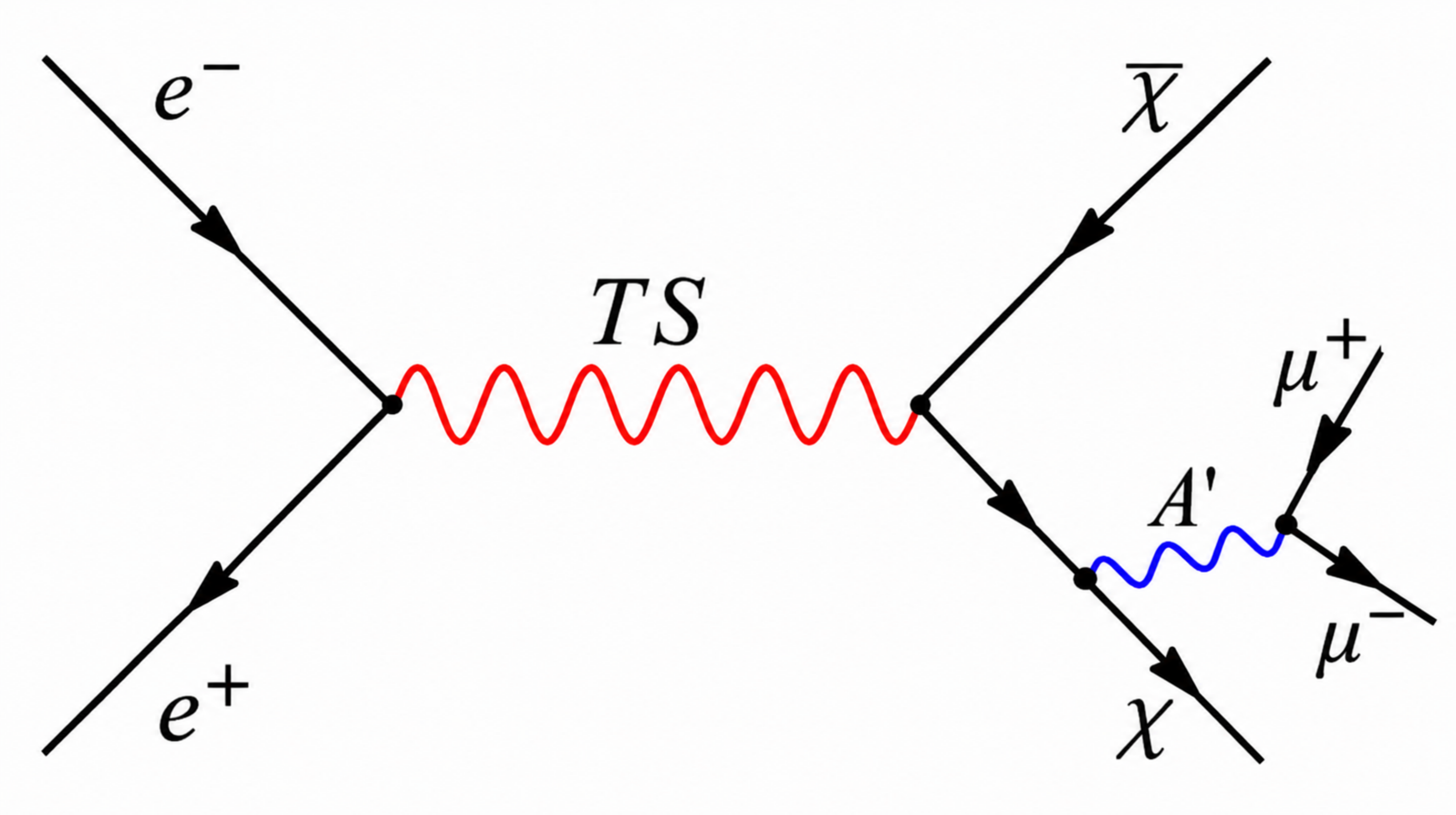}}
\caption{An electron interacts with a positron, mediating the torsion field (TS) that converts into two dark matter particles ($\chi$ and $\bar{\chi}$), with one radiating a dark gauge boson A$^{\prime}$ $(\text{i.e.~} e^{+}e^{-} \rightarrow TS \rightarrow A'\chi\bar{\chi})$, which decays to a dimuon \cite{R1}.}
\label{fig1}
\end{figure}
%%%%%%%%%%%%%%%%%%%%%%%%%%%%%%%%%%%%%%%%%%%%

The simplified model under consideration is rooted in Einstein-Cartan (EC) gravity and explores dark matter production in conjunction with a new neutral dark gauge boson, A$^{\prime}$ \cite{R1}.

In the simplified $U(1)_{D}$ gauge-symmetry model with an Einstein-Cartan portal, the Standard Model (SM) is extended to include a dark sector. This sector includes a neutral dark gauge boson, $A'_{\mu}$, which is associated with an additional $U(1)_{D}$ gauge group, and a Dirac fermion represented by $\chi$. The pertinent Lagrangian for this setup can be found in reference \cite{R1},
\begin{equation}
\mathcal{L} = \mathcal{L}_D + \bar{\chi}(i\gamma^{\mu}D_{\mu} - M_{\chi})\chi + ... ~.
\label{equ1}
\end{equation}
In formula \ref{equ1}, the covariant derivative is defined as \(D_{\mu} = \partial_{\mu} + i\text{g}_{\eta}\gamma^{5}S_{\mu} + i\text{g}_{D} A^{\prime}_{\mu}\). 
The DM mass is represented by \(M_{\chi}\). 
In contrast, the coupling of the $A'_{\mu}$ to DM is denoted as \(\text{g}_{D} = 1.0\), in line with the recommendations put forth by the LHC DM Working Group \cite{DMrecommendations}.

The effective Lagrangian includes interaction terms between the torsion field ($S_{\mu}$) and the Dirac fermion $(\psi)$, as detailed in \cite{R1},
\begin{equation}
\mathcal{L}_D = \bar{\psi}i\gamma^{\mu}(\partial_{\mu} + i\text{g}_{\eta}\gamma^{5}S_{\mu} + ...)\psi + m\bar{\psi}\psi.
\label{equ2}
\end{equation}

Based on equation \ref{equ2}, the torsion field can interact with both the SM and hidden fermions through its axial-vector component, which has a universal coupling constant \( \text{g}_{\eta} \) valued at \( 1/8 = 0.125 \) in the classical limit.
In the case of a dynamic torsion field, the classical value of \(\text{g}_{\eta} = 1/8\) becomes unstable due to quantum corrections, which cause \(\text{g}_{\eta}\) to vary depending on the energy scale \cite{R1}. As a result, we will consider the fermion-torsion coupling \(\text{g}_{\eta}\) as a free parameter for our upcoming analysis.

The production of the $A'$ particle can occur through bremsstrahlung processes, specifically involving electron-positron collisions with a dark sector fermion, $\chi$, mediated by a torsion field (TS). In this model, the $A'$ particle can be produced if its mass ($M_{A'}$) is less than twice that of $\chi$ (i.e., $M_{A'} < 2M_{\chi}$) \cite{R1}. Subsequently, the $A'$ decays into a dimuon, which is the primary search channel, as illustrated in Figure \ref{fig1}.

The results from Relic abundance and direct detection suggest that the contribution of $\chi$ to dark matter is consistent with cosmological constraints on millicharged dark matter, which remain below 1\% for $M_{\chi} < 100$ GeV \cite{R1}. Therefore, our analysis will concentrate on the muonic decay of $A'$ with a specified dark matter mass of $M_{\chi} = 90$ GeV.

As mentioned earlier, the coupling between fermions and torsion (\( \text{g}_{\eta} \)) exhibits variations compared to the predictions made by the Einstein-Cartan theory. The constraints derived from the LHC indicate that the torsion mass scale (\( M_{TS} \)) must be heavier than \(5\) TeV \cite{zprimeCMS, zprimeATLAS}, corresponding to $pp \rightarrow TS \rightarrow l^{+}l^{-}$ \cite{R1}. 
In these situations, we expect the production of the \( A' \) particle, which would be highly boosted and would also show significant missing energy linked to dark-sector fermions \cite{R1}. Thus, we performed our analysis under the assumption that \( M_{TS} > 5 \) TeV, treating the model parameters \( M_{A'} \) and \( \text{g}_{\eta} \) as free variables.

%=================================================
%=================================================
\section{Monte Carlo simulation of the SM backgrounds and signal samples}
\label{section:MCandDat}
%=================================================
%=================================================
The background processes in the SM that lead to the production of muon pairs in the signal region involve a range of interactions. A primary source is the production of Z bosons, which can give rise to muon pairs as in the reaction $e^{+}e^{-} \rightarrow \mu^+\mu^-$. We also note significant contributions from top quark pair production, particularly the process $\text{t}\bar{\text{t}} \rightarrow \mu^+\mu^- + 2b + 2\nu$. Additionally, diboson production plays a crucial role, with various pathways such as $W^{+}W^{-} \rightarrow l^+l^- + 2\nu$ (where $l$ can be either a muon or an electron), as well as $ZZ \rightarrow \mu^+\mu^- + 2\nu$ and $ZZ \rightarrow 4\mu$.

The signal samples generated from the EC simplified model, along with the relevant SM background processes, were produced using the WHIZARD event generator, version 3.1.1 \cite{whizard}. To account for the effects of initial-state radiation (ISR), we incorporated Pythia 6.24, which serves as the parton shower model and handles hadronization \cite{R34}. Throughout these calculations, we maintained an electron beam polarization of 80\% and a positron beam polarization of 30\%, as detailed in the ILC Snowmass Report \cite{ILCSnowmass}.

A fast simulation for the ILCgen detector has been developed, accompanied by parameterizations for a generic ILC detector \cite{ilcgen1, ilcgen2}. This simulation is integrated with the DELPHES package \cite{delphes}. The generated simulations were based on electron-positron collisions at the ILC, targeting a \( \sqrt{s} = 500 \) GeV, mirroring the conditions of Run 1.
%===========================================================
%======= MCS data Sets ===================================
\begin{table} [h!]
\small
\centering
\begin {tabular} {|c|c|c|c|}
\hline
Process \hspace{1.0cm}  & Generator & $\sigma \times \text{BR} ~(\text{fb})$ & Order \\
\hline
\hline
$\text{$e^{+}e^{-}$}\rightarrow\mu^{+}\mu^{-}$ & Whizard & 1767 & LO\\
\hline
WW  $\rightarrow l^{+}l^{-} + 2\nu$ & Whizard & 931 & LO \\
\hline
ZZ  $\rightarrow\mu^{+}\mu^{-} + 2\nu$  & Whizard & 3.7 & LO \\
\hline
ZZ  $\rightarrow4\mu$ & Whizard & 0.5 & LO \\
\hline
$\text{t}\bar{\text{t}}\rightarrow\mu^{+}\mu^{-} + 2b + 2\nu$ & Whizard& 10.4 & LO \\
\hline
\end {tabular}
\caption{Simulated SM backgrounds from ILC electron-positron collisions ($\sqrt{s} = 500$ GeV) are presented, including sample names, decay channels, generators, cross-sections, branching ratios, and generation order.}
\label{table:tab3}
\vspace{3pt}
\end{table}
%===========================================================

Table \ref{table:tab3} outlines the Monte Carlo (MC) simulations used to generate the SM background samples, along with their corresponding leading-order cross-sections. The signal samples, as well as the SM background processes, were derived from these simulations and normalized based on their cross-sections, utilizing an integrated luminosity of $\mathcal{L}_{\mathrm{int}} = 4 \, \text{ab}^{-1}$.

This analysis takes into account several systematic uncertainties that play an important role in the results. The integrated luminosity alone contributes an uncertainty of 0.26\%, while the shape of the luminosity spectrum adds a substantial 5\%. Additionally, the beam polarization is estimated to fluctuate between 0.02\% and 0.08\%, and there is an uncertainty of 0.2\% regarding the beam energy. The performance of the DELPHES detector, especially in terms of tracking and muon energy resolution, contributes an approximate 4\% uncertainty. With all these factors considered, a flat overall uncertainty of 10\% has been applied to account for these systematic effects \cite{monoPhoton-ilc1,monoPhoton-ilc2,delphes-systematics}.
%%%%%%%%%%%%% plots step-1 %%%%%%%%%%%%%%%%%%%%%%%%%%%%%%%
\begin{figure} [h!]
\centering
\resizebox*{8.cm}{!}{\includegraphics{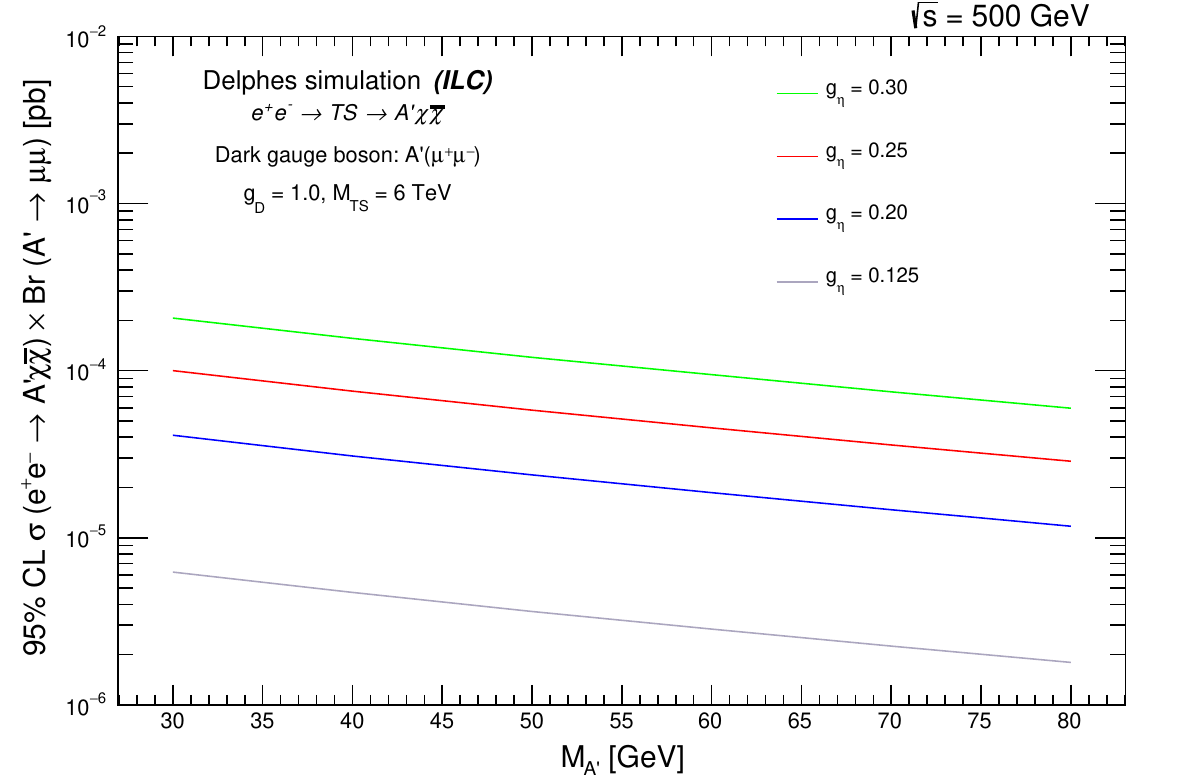}}
\caption{Dependence of cross sections $\sigma(e^{+}e^{-} \rightarrow TS \rightarrow A'\chi\bar{\chi})$ times branching ration $Br(A' \rightarrow \mu^{+}\mu^{-})$, in the framework of the EC portal, on the $A'$ mass with $\sqrt{s}$ = 500 GeV for different values of $\text{g}_{\eta}$.}
\label{figure:SigmaVsMd}
\end{figure}
%%%%%%%%%%%%%%%%%%%%%%%%%%%%%%%%%%%%%%%%%%%%

The production cross-sections $\sigma(e^{+}e^{-} \rightarrow TS \rightarrow A'\chi\bar{\chi})$ multiplied by the branching ratio $Br(A' \rightarrow \mu^{+}\mu^{-})$ have been plotted against the mass of $A'$ for different values of $\text{g}_{\eta}$ in Figure \ref{figure:SigmaVsMd}, utilizing a scenario with a large $M_{TS}$ ( $M_{TS} = 6$ TeV). Our observations indicate that the production cross section in scenarios featuring a high $\text{g}_{\eta}$ coupling is notably greater than that observed with the classical coupling of $\text{g}_{\eta} = 1/8$ (0.125). 

%Using these simulations, we estimated the signal samples and the SM background processes, normalizing them to their respective cross sections and $\mathcal{L}_{\mathrm{int}} = 4 \, \text{ab}^{-1}$.

%=================================================
%=================================================
\section{Event selection and background reduction}
\label{section:AnSelection}
%=================================================
%=================================================
The event selection process is designed to reconstruct a final state with two low-transverse-momentum muons $(p^{\mu}_{T})$, along with missing energy accounting for any invisible particles. To achieve this, we apply various cuts on a range of kinematic parameters during selection.

Both muons must satisfy certain pre-selection criteria to qualify for analysis. These criteria include a transverse momentum $p^{\mu}_{T}$ (in GeV) that exceeds 10, a pseudo-rapidity $|\eta^{\mu}|$ of less than 2.5, and an isolation condition defined by $\Sigma_{i} p^{i}_{T}/p^{\mu}_{T} < 0.1$. The isolation criterion, $\Sigma_{i} p^{i}_{T}/p^{\mu}_{T} < 0.1$, is implemented using DELPHES software to 
get rid of muons that arise within jets. 

%Specifically, this condition mandates that the scalar sum of the transverse momenta ($p_{T}$) of all muon tracks within a cone of $\Delta R = 0.5$ surrounding the muon candidate—excluding the candidate itself—should not exceed 10\% of the muon's $p_{T}$.
The pre-selection criteria are outlined in Table \ref{cuts}. Each event is chosen based on the presence of a pair of oppositely charged muons.

%==== Final selection table ================
\begin{table} [h!]
\centering
    \begin{tabular}{|c|c|}
   % \begin {tabular} {| l \space |c|c|}
\hline
Pre-selection & Final selection  \\
\hline
    \hline
  $p^{\mu}_{T} >$ 10 GeV &  $p^{\mu}_{T} >$ 10 GeV   \\
  $|\eta^{\mu}| <$ 2.5   & $|\eta^{\mu}| <$ 2.5  \\
  $\Sigma_{i} p^{i}_{T}/p^{\mu}_{T} < 0.1$ &  $\Sigma_{i} p^{i}_{T}/p^{\mu}_{T} < 0.1$\\
  $M_{\mu^{+}\mu^{-}} > 10$ GeV& $M_{A^{\prime}} - 5 < M_{\mu^{+}\mu^{-}} < M_{A^{\prime}} + 5$\\
  %&$|p_{T}^{\mu^{+}\mu^{-}}- E_{T}^{\text{miss}}|/p_{T}^{\mu^{+}\mu^{-}} <$ 0.1 \\
  &$|E^{\mu^{+}\mu^{-}} - E^{\text{miss}}|/E^{\mu^{+}\mu^{-}} <$ 0.2 \\
  &$H_{P} + E_{T}^{\text{miss}} < 300$ GeV\\
  &\( \Delta R(\mu^{+}\mu^{-}) < 1.5\) \\     
  %&$\text{cos}(\text{angle}_{3D})$ $< -0.9$ \\ 
  &$\Delta\phi_{\mu^{+}\mu^{-},\vec{E}_{T}^{\text{miss}}} >$ 3.0 rad \\
  &$N_{jets} < 1$ \\
   \hline
\end{tabular}
\caption{Overview of the event selection criteria utilized in the analysis.}
\label{cuts}
\end{table}
%=============================================================

\begin{figure} %[h!]
\centering
\resizebox*{8.cm}{!}{\includegraphics{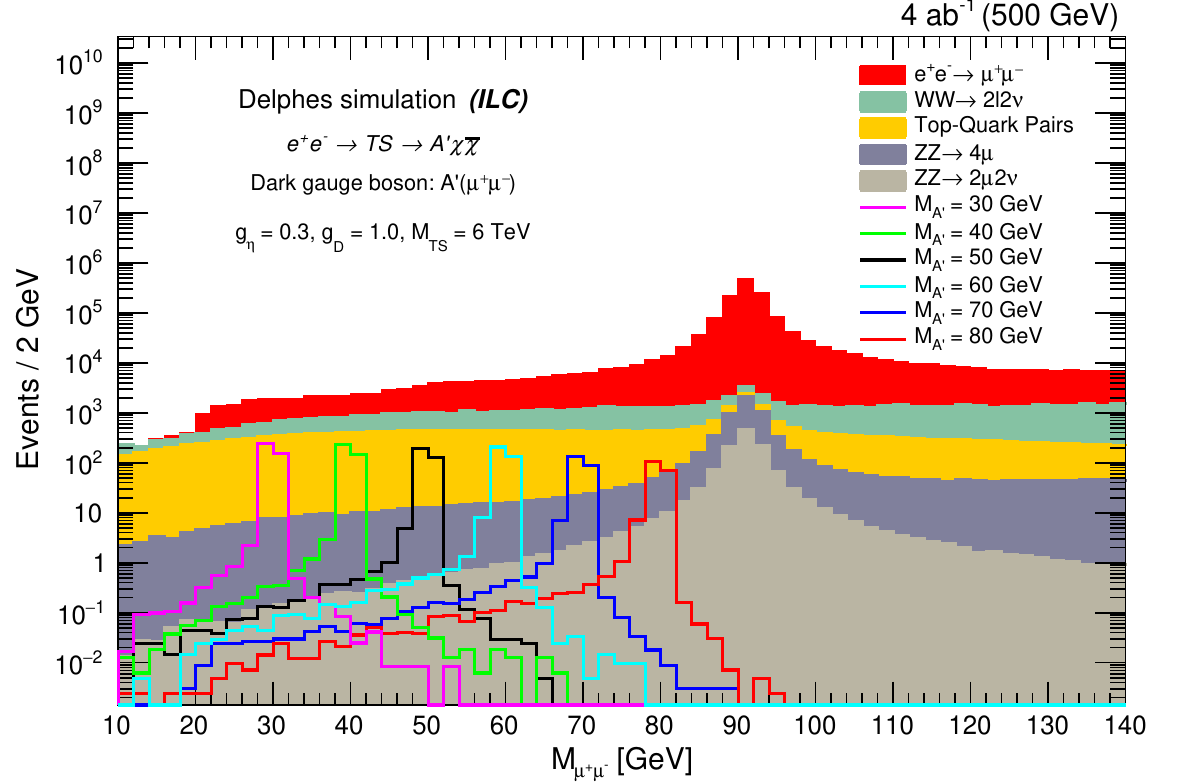}}
\caption{The invariant mass plot ($M_{\mu^{+}\mu^{-}}$) for pre-selected events (listed in Table \ref{cuts}), showing estimated SM backgrounds and different $M_{A'}$ masses based on the EC simplified model with $\text{g}_{\eta} = 0.3$, $\text{g}_{D} = 1.0$, and $M_{TS} = 6$ TeV.}
\label{figure:fig3}
\end{figure}

Figure \ref{figure:fig3} depicts the distribution of the dimuon invariant mass ($M_{\mu^{+}\mu^{-}}$) for events that have met the pre-selection criteria detailed in Table \ref{cuts}, specifically for values of $M_{\mu^{+}\mu^{-}}$ greater than 10 GeV. The histograms show the SM background in various stacked colors. In contrast, the signals from the EC simplified model, generated for different mass values of $M_{A'}$, are illustrated by distinct colored lines. The coupling constants are held constant at $\text{g}_{\eta} = 0.30$, $\text{g}_{D} = 1.0$, and  $M_{TS} = 6$ TeV. These lines are superimposed to highlight the relationships between the different masses.
%%%%%%%%%%%%% plots step-1 %%%%%%%%%%%%%%%%%%%%%%%%%%%%%%%
%%%%%%%%%%%%% plots step-1 %%%%%%%%%%%%%%%%%%%%%%%%%%%%%%%
%%%%%%%%%%%%%%%%%%%%%%%%%%%%%%%%%%%%%%%%%%%%

%============================================================

Figure \ref{figure:fig3} illustrates that the signal samples are heavily intertwined with background events throughout the entire invariant mass spectrum. As will be discussed in the next paragraph, it is essential to implement stricter criteria to effectively distinguish the signals from the SM backgrounds.

%=============================================================
%=============================================================
%\subsection{Event final selection and efficiencies}
%\label{section:finalcuts}
%%%%%%%%%%%%% plots step-1 %%%%%%%%%%%%%%%%%%%%%%%%%%%%%%%

%============================================================
%============================================================
%%%%%%%%%%%%% event selection %%%%%%%%%%%%%%%%%%%%%%%%%%%%%%%
%============================================================
%============================================================
%============================================================
%============================================================
%%%%%%%%%%%%% plots step-1 %%%%%%%%%%%%%%%%%%%%%%%%%%%%%%%
\begin{figure*}
\centering
\subfigure[]{
  \includegraphics[width=75mm]{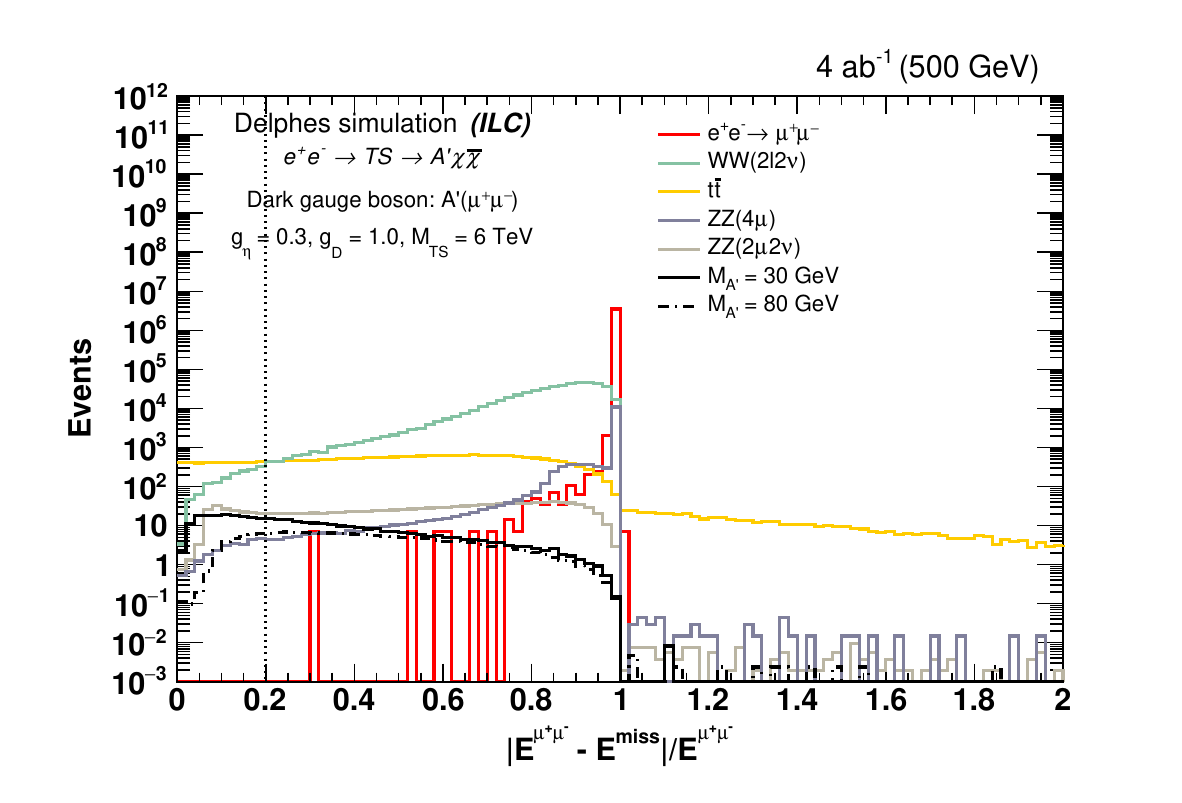}
  \label{figure:ptdiff}
}
%\hspace{0mm}
%\centering
\subfigure[]{
  \includegraphics[width=75mm]{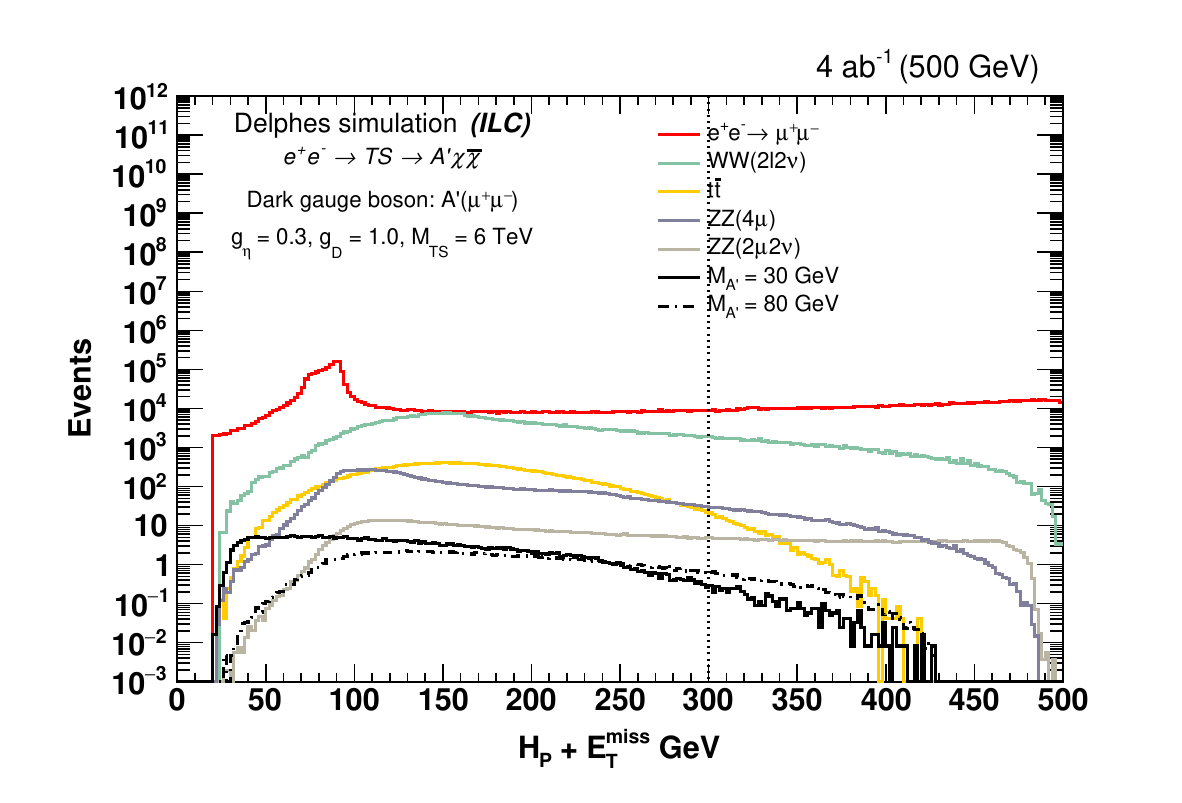}
  \label{figure:3Dangle}
}
\\
\subfigure[]{
  \includegraphics[width=75mm]{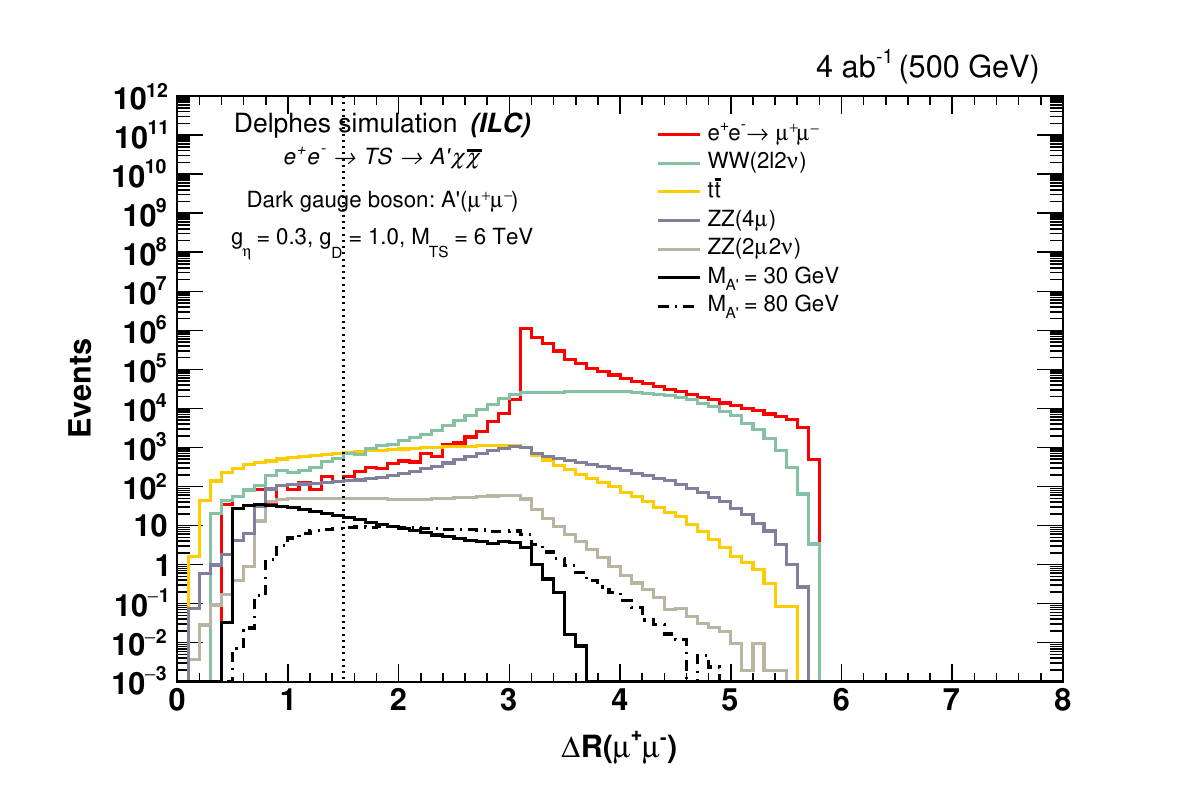 }
  \label{figure:deltar}
}
%\hspace{0mm}
\subfigure[]{
  \includegraphics[width=75mm]{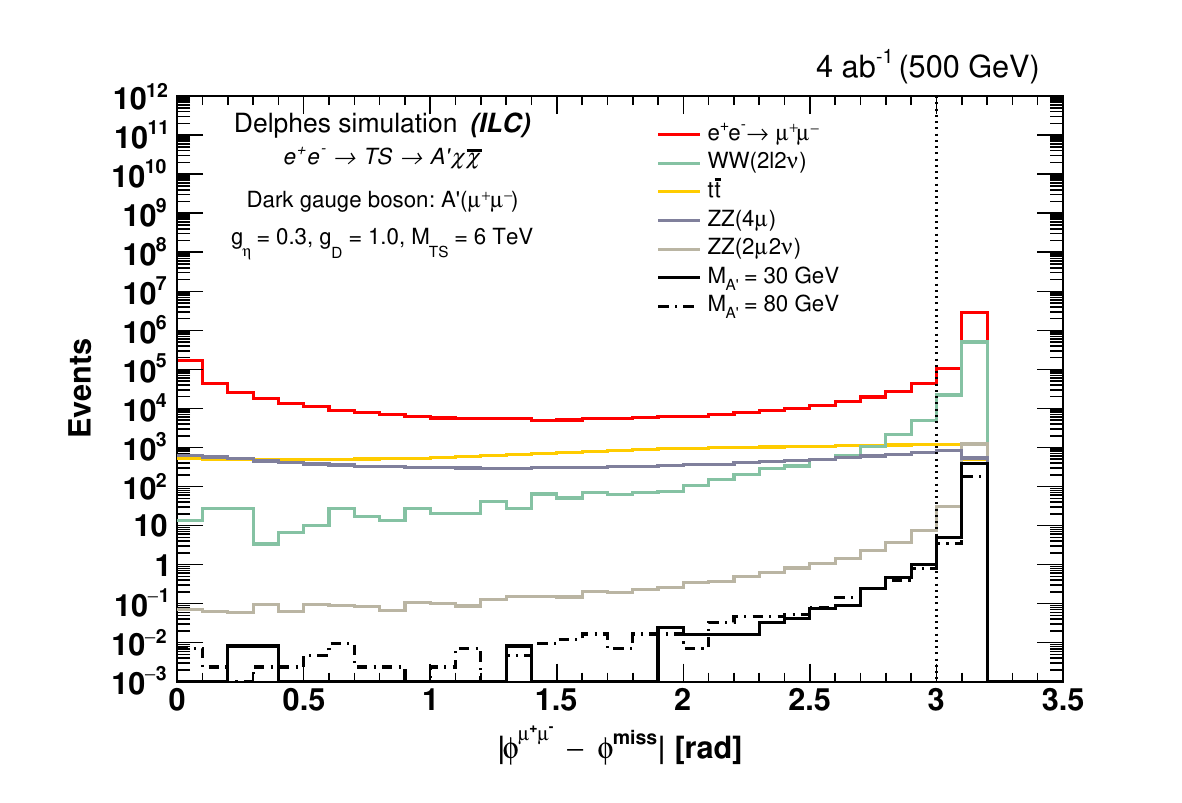}
  \label{figure:deltaphi}
}
\\
\subfigure[]{
  \includegraphics[width=75mm]{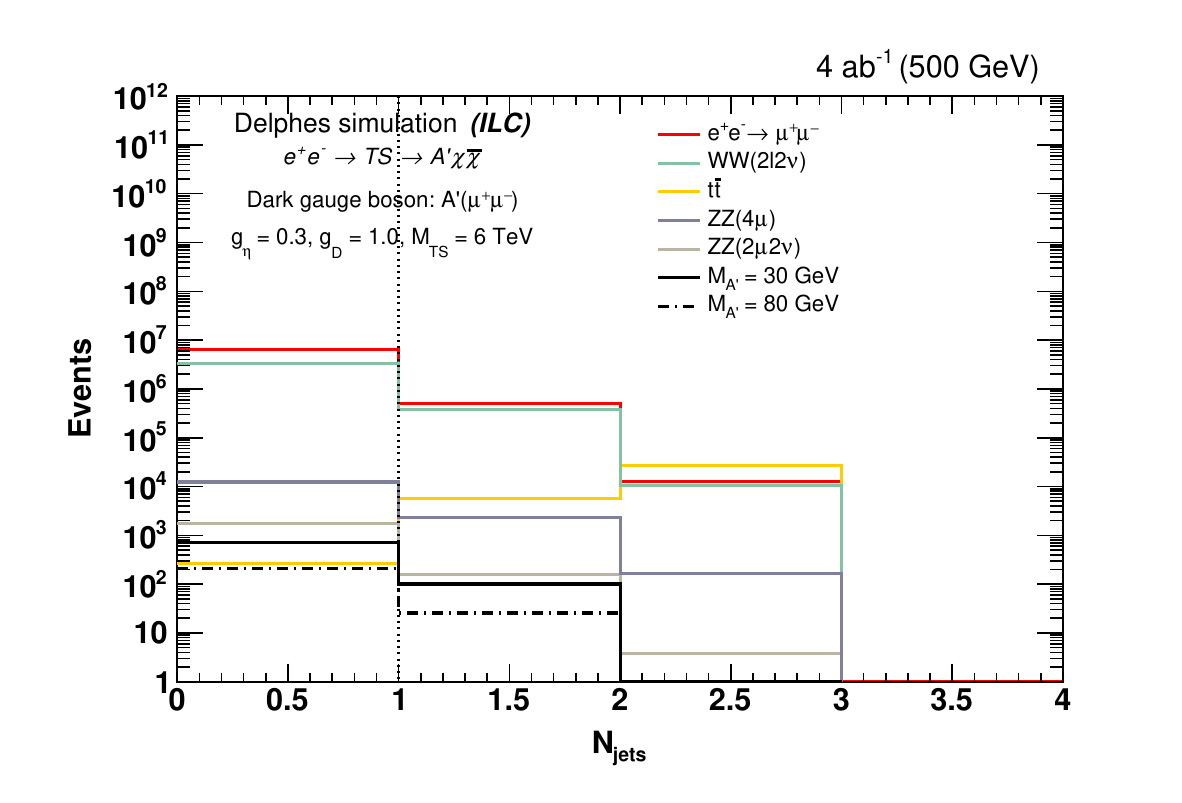}
  \label{figure:njets}
}
\caption{The plots of five variables for dimuon events, with each muon passing the pre-selection in Table \ref{cuts}, include $|E^{\mu^{+}\mu^{-}} - E^{miss}|/E^{\mu^{+}\mu^{-}}$ \ref{figure:ptdiff}, 
$H_{P} + E_{T}^{miss}$ \ref{figure:3Dangle},
$\Delta R(\mu^{+}\mu^{-})$ \ref{figure:deltar},
$\Delta \phi$ \ref{figure:deltaphi}, and $N_{jets}$ \ref{figure:njets}. The model corresponds to EC gravity with $M_{A'} = 30$ and 80 GeV,  $M_{TS} = 6$ TeV, and SM backgrounds. Vertical dashed lines indicate cut values for each variable.}
\label{figure:fig70}
\end{figure*}
%============================================================
In addition to the pre-selection criteria, we introduced additional stringent cuts on five key variables.
Thus, in the current analysis, we evaluate the normalized difference between the energy of the dimuon \( (E^{\mu^{+}\mu^{-}}) \) and the missing energy \( (E^{\text{miss}}) \). We require this difference to be less than 0.2, as indicated by the condition \( |E^{\mu^{+}\mu^{-}} - E^{\text{miss}}|/E^{\mu^{+}\mu^{-}} < 0.2 \). 
We also establish a criterion for the quantity $(H_{P} + E_{T}^{miss})$, which is presented in \cite{cms_vll, vll_atlas}. In this context, $H_{P}$ represents the scalar sum of the transverse momenta of all charged muons involved in the channel, thus $(H_{P} + E_{T}^{miss}) <$ 300 GeV.
Moreover, we restrict the angular separation \( \Delta R(\mu^{+}\mu^{-}) \) between the two opposite-sign muons, ensuring it remains below 1.5. 
Additionally, we compute the azimuthal angle difference \( \Delta\phi_{\mu^{+}\mu^{-},\vec{E}^{\text{miss}}_{T}} \), which reflects the variation between the azimuthal angles of the dimuon and the missing transverse energy \( (|\phi^{\mu^{+}\mu^{-}} - \phi^{\text{miss}}|) \). This angle difference must exceed 3.0 radians.
Finally, we limit the total number of jets \( (N_{jets}) \) with \( p^{j}_{T} > 20 \) GeV and \( |\eta^{j}| < 2.5 \) to less than 1.
%We also establish a criterion for the cosine of the three-dimensional angle between the direction of the missing transverse energy and that of the dimuon. To confirm that they are oriented back-to-back, we require that \( \cos(\text{Angle}_{3D}) < -0.9 \). 

The plots presented in Figure \ref{figure:fig70} show the distribution of specific variables for two signal presentations of the EC model, featuring \(M_{A'}\) values of 30 and 80 GeV, with \( M_{TS} = 6\) TeV and \(\text{g}_{\eta} = 0.30\). The figure also includes SM backgrounds for comparison. These variables are illustrated for both the EC signal sample and the SM backgrounds in relation to dimuon events that satisfy the pre-selection criteria specified in Table \ref{cuts}.

The first variable is $|E^{\mu^{+}\mu^{-}} - E^{\text{miss}}|/E^{\mu^{+}\mu^{-}}$, shown in Figure \ref{figure:ptdiff}. 
The second variable is $(H_{P} + E_{T}^{miss})$, is illustrated in Figure \ref{figure:3Dangle}. 
The third variable, the angular distance between the two muons, \( \Delta R(\mu^{+}\mu^{-}) \), is shown in Figure \ref{figure:deltar}. 
The fourth variable, \( \Delta\phi_{\mu^{+}\mu^{-},\vec{E}^{\text{miss}}_{T}} \), presented in Figure \ref{figure:deltaphi}. 
%The fourth variable, \( \text{cos}(\text{Angle}_{3D}) \), is illustrated in Figure (\ref{figure:3Dangle}). 
Finally, \( N_{jets} \) is displayed in Figure \ref{figure:njets}. Vertical dashed lines indicate the selected cut values for each variable.

\section{Results and statistical analysis}
\label{section:Results}
%=================================================
%=================================================

%%%%%%%%%%%%% plots step-1 %%%%%%%%%%%%%%%%%%%%%%%%%%%%%%%
\begin{figure} [h!]
\centering
\resizebox*{8.cm}{!}{\includegraphics{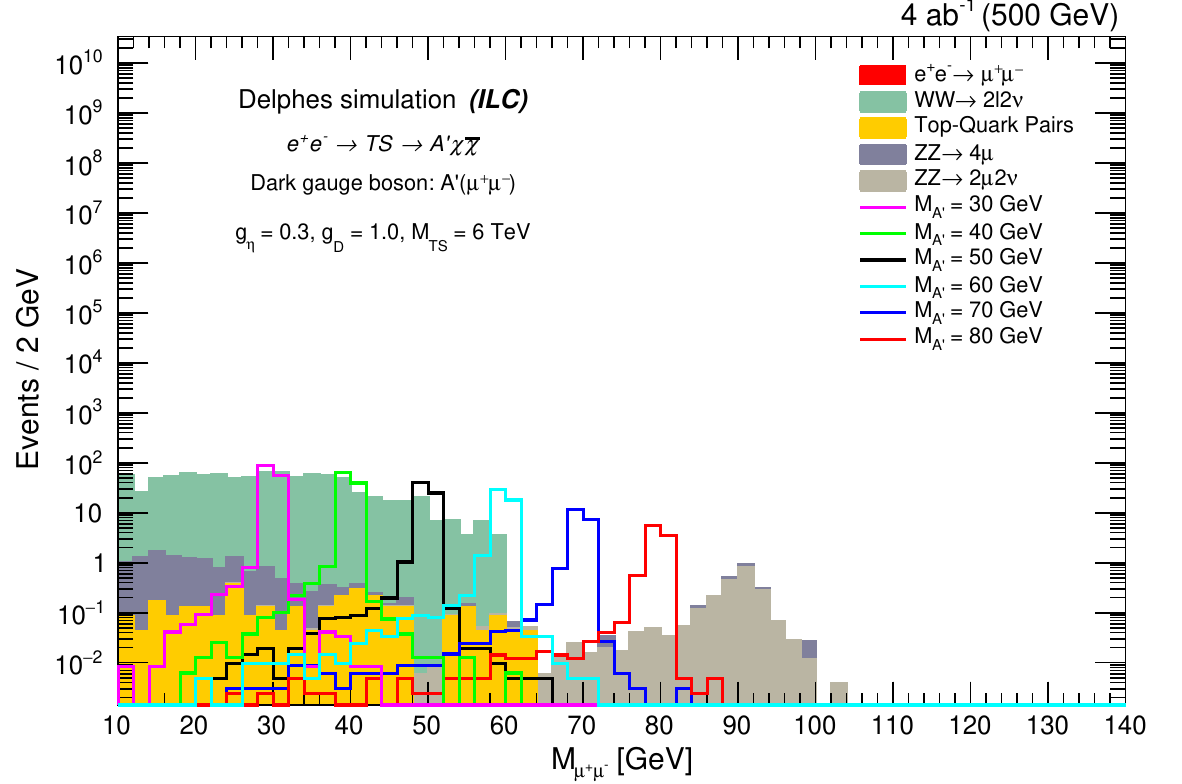}}
\caption{The invariant mass spectrum for events meeting the final selection in Table \ref{cuts} except the cut ($M_{A^{\prime}} - 5 < M_{\mu^{+}\mu^{-}} < M_{A^{\prime}} + 5$), considering estimated SM backgrounds and various $M_{A'}$ masses from the EC simplified model, with coupling constants $\text{g}_{\eta} = 0.3$, $\text{g}_{D} = 1.0$, and $M_{TS} = 6$ TeV.}
\label{figure:masssemifinal}
\end{figure}
%%%%%%%%%%%%%%%%%%%%%%%%%%%%%%%%%%%%%%%%%%%%

Figure \ref{figure:masssemifinal} illustrates the invariant mass spectrum for events that satisfy the final selection criteria outlined in Table \ref{cuts}, except for the cut ($M_{A^{\prime}} - 5 < M_{\mu^{+}\mu^{-}} < M_{A^{\prime}} + 5$). 
The histograms depict the estimated SM backgrounds alongside several $A'$ mass values. These were generated using the EC simplified model, with coupling constants set to $\text{g}_{\eta} = 0.30$, $\text{g}_{D} = 1.0$, and a mass  $M_{TS} = 6$ TeV.

As illustrated in Figure \ref{figure:masssemifinal}, there is a noticeable decline in the SM backgrounds. At the same time, signal samples with masses of $M_{A'} > 40$ GeV begin to stand out more clearly against the backgrounds.

Table \ref{table:tab8} displays the number of events that satisfy the final selection criteria across dimuon mass bins \((M_{A'} - 5 < M_{\mu^{+}\mu^{-}} < M_{A'} + 5)\) with coupling constants \(\text{g}_{D} = 1.0\) and \(\text{g}_{\eta} = 0.30\), and \( M_{TS} = 6\) TeV. Yields include relevant SM backgrounds based on the EC simplified model with \(M_{A'} = 30, 40, ..., 80\) GeV, calculated with \(\mathcal{L}_{\mathrm{int}} = 4\) ab\(^{-1}\) at \(\sqrt{s} = 500\) GeV. We combine total statistical and systematic uncertainties in quadrature.

%%%%%%%%%%%%%%%%%%%%%%%%%%%%%%%%%%%%%%%%%%%%%%%%%%%%%%%%%%%%%%%%%
\begin{table*}
\centering
%\begin{flushleft}
%\tiny
%\scriptsize
\fontsize{7.0pt}{10pt}
\selectfont
%\tiny
%\centering
%--------------
\begin {tabular} {|l|c|c|c|c|c|c|}
\hline
$M_{\mu^{+}\mu^{-}}$ (GeV) & [25,35] & [35,45] & [45,55] & [55,65] & [65,75] &[75,85] \\
\hline
\hline
$t\bar{t}$ 
&$  0.4 \pm   0.6$ 
&$  1.0 \pm   1.0$
&$  0.3 \pm   0.5$
&$  0.2 \pm   0.5$
&$  0.0 \pm   0.0$
&$  0.0 \pm   0.0$

\\
\hline
$WW$ 
&$274.1 \pm  32.0$
&$189.5 \pm  23.4$
&$ 57.5 \pm   9.5$
&$ 13.5 \pm   3.9$
&$  0.0 \pm   0.0$
&$  0.0 \pm   0.0$

\\
\hline
$ZZ \rightarrow 2\mu2\nu$
&$ 0.01 \pm  0.11$
&$ 0.03 \pm  0.16$
&$ 0.03 \pm  0.16$
&$ 0.05 \pm  0.20$
&$ 0.1 \pm  0.3$
&$ 0.3 \pm  0.5$

\\ 
\hline
$ZZ \rightarrow 4\mu$
&$  2.4 \pm   1.6$
&$  0.6 \pm   0.8$
&$  0.1 \pm   0.3$
&$  0.0 \pm   0.0$
&$  0.0 \pm   0.0$
&$  0.0 \pm   0.0$

\\
\hline
Sum Bkgs 
&$276.9 \pm  32.3$
&$191.1 \pm  23.6$
&$ 57.9 \pm   9.6$
&$ 13.8 \pm   4.0$
&$  0.1 \pm   0.3$
&$  0.3 \pm   0.5$

\\
\hline
\hline
EC signal  
&$147.0 \pm  19.1$
&$104.9 \pm  14.7$
&$ 66.0 \pm  10.5$
&$ 38.2 \pm   7.3$
&$ 20.1 \pm   4.9$
&$  9.6 \pm   3.2$ 

\\
\hline

%\hline
\end{tabular}
\caption{The number of events meeting the final selection criteria is shown for various invariant mass bins $(M_{A'}-5<M_{\mu^{+}\mu^{-}}<M_{A'}+5)$, including SM backgrounds and EC simplified model signals for $\mathcal{L}_{\mathrm{int}} = 4$ ab$^{-1}$,  $M_{TS} = 6$ TeV, and coupling constants $\text{g}_{\eta} = 0.30$, $\text{g}_{D} = 1.0$. The total uncertainty from statistical and systematic components is indicated.}
\label{table:tab8}
\end{table*}
%%%%%%%%%%%%%%%%%%%%%%%%%%%%%%%%%%%%%%%%%%%%%%%%%%%%%%%%%%%%%%%%%%%%%%%%%%%

\begin{figure} [h!]
\centering
\resizebox*{8.cm}{!}{\includegraphics{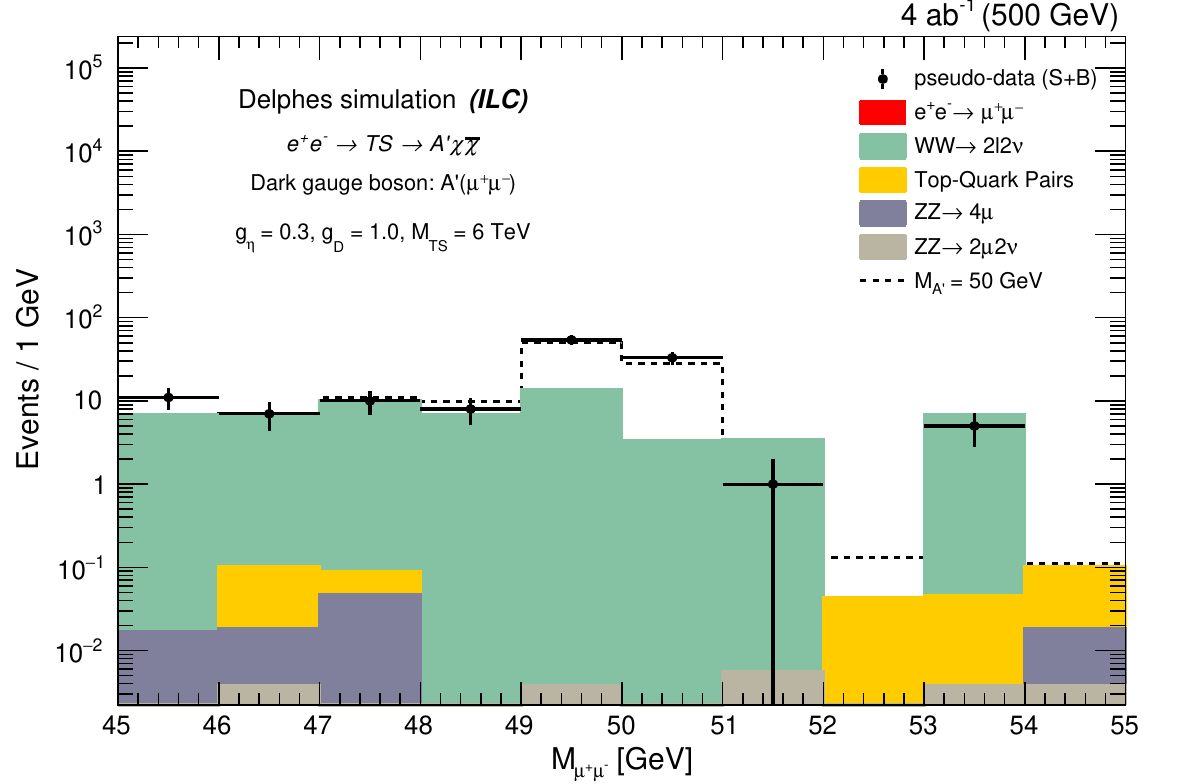}}
\caption{Dimuon invariant mass spectrum for a 4 ab$^{-1}$ pseudo-experiment including a 50 GeV $A^{\prime}$ signal, compared to SM background estimates for the $WW\rightarrow 2l2\nu$,
$ZZ\rightarrow 2\mu2\nu$, $ZZ\rightarrow 4\mu$, and $t\bar{t}$ events passing the final selection listed in table \ref{cuts}.
Based on the EC simplified model, with the coupling constants $\text{g}_{\eta} = 0.30$, $\text{g}_{D} = 1.0$, and  $M_{TS} = 6$ TeV.}
\label{figure:mass50}
\end{figure}

The dimuon invariant mass plot displayed in Figure \ref{figure:mass50} illustrates the results of a pseudo-experiment conducted within the mass range of 45 to 55 GeV. 
The toy dataset represented in this figure encompasses both the total SM backgrounds and the signal from the effective contact (EC) simplified model with a mass of \(M_{A'} = 50\) GeV. We generated these toy data points using Poisson statistics \cite{particle-data-group}, which are shown as solid black dots.
The histograms for the SM backgrounds and the signal sample are stacked for clarity. This plot reveals a notable possible excess of events, appearing as a peak at \(M_{A'} = 50\) GeV, which corresponds to approximately 129 signal events. This finding indicates that the final analysis selection effectively differentiates the signal from the background, thereby facilitating the identification of the signal mass peak. 

\begin{comment}
To account for statistical fluctuations in expected event yields, we created toy Monte Carlo datasets based on Poisson statistics. For each bin of the relevant kinematic distributions, we calculated the expected number of events as the sum of signal and background contributions, represented as \(N_i^{\mathrm{exp}}=N_i^{\mathrm{sig}}+N_i^{\mathrm{bkg}}\). The observed number of events for each toy dataset was then randomly drawn from a Poisson distribution with a mean equal to this expected yield, noted as \(N_i^{\mathrm{toy}}\sim\mathrm{Poisson}(N_i^{\mathrm{exp}})\). This method effectively mimics the statistical fluctuations typical in a counting experiment, enabling us to explore their influence on the signal observables and assess the estimated sensitivity of the proposed ILC search. The statistical uncertainty tied to the expected event count is determined by \(\sigma_i=\sqrt{N_i^{\mathrm{exp}}}\), assuming that the events follow an independent Poisson distribution.
\end{comment}

%%%%%%%%%%%%% plots step-1 %%%%%%%%%%%%%%%%%%%%%%%%%%%%%%% 

The shape-based analysis examines the dimuon mass distribution $(M_{\mu^{+}\mu^{-}})$ in bins around the dark gauge boson mass $(M_{A'} - 5 < M_{\mu^{+}\mu^{-}} < M_{A'} + 5)$, using events from the final selection criteria in Table \ref{cuts} as discriminators. We employed the profile likelihood method for statistical analysis and conducted a test based on the $M_{\mu^{+}\mu^{-}}$ distributions. Using the modified frequentist construction CLs \cite{R58, R59} and the asymptotic approximation \cite{R2}, we established exclusion limits on the signal cross sections and branching fraction Br($A^{\prime} \rightarrow \mu^{+}\mu^{-}$) at a 95\% confidence level, treating systematic uncertainties as nuisance parameters.

\begin{figure} [t!]
\centering
\subfigure[]{
\includegraphics[width=80mm]{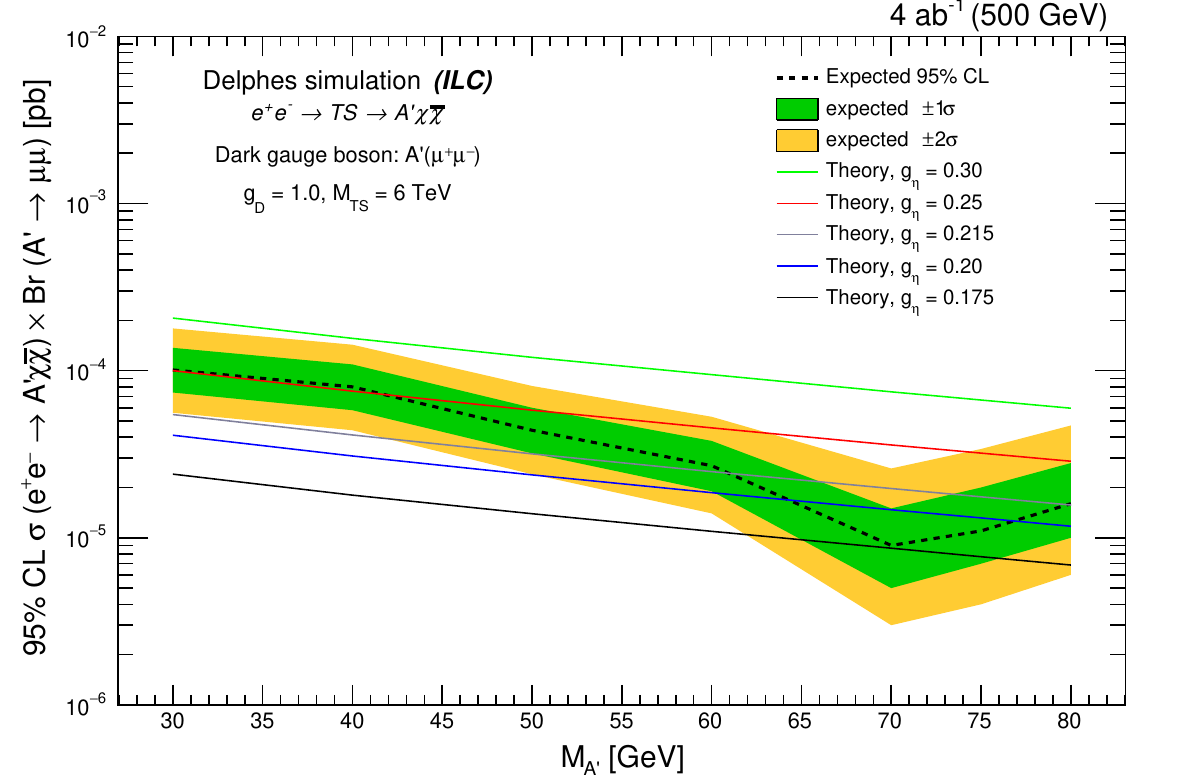}
  \label{limit:5tev}
  }
%\\
\subfigure[]{
\includegraphics[width=80mm]{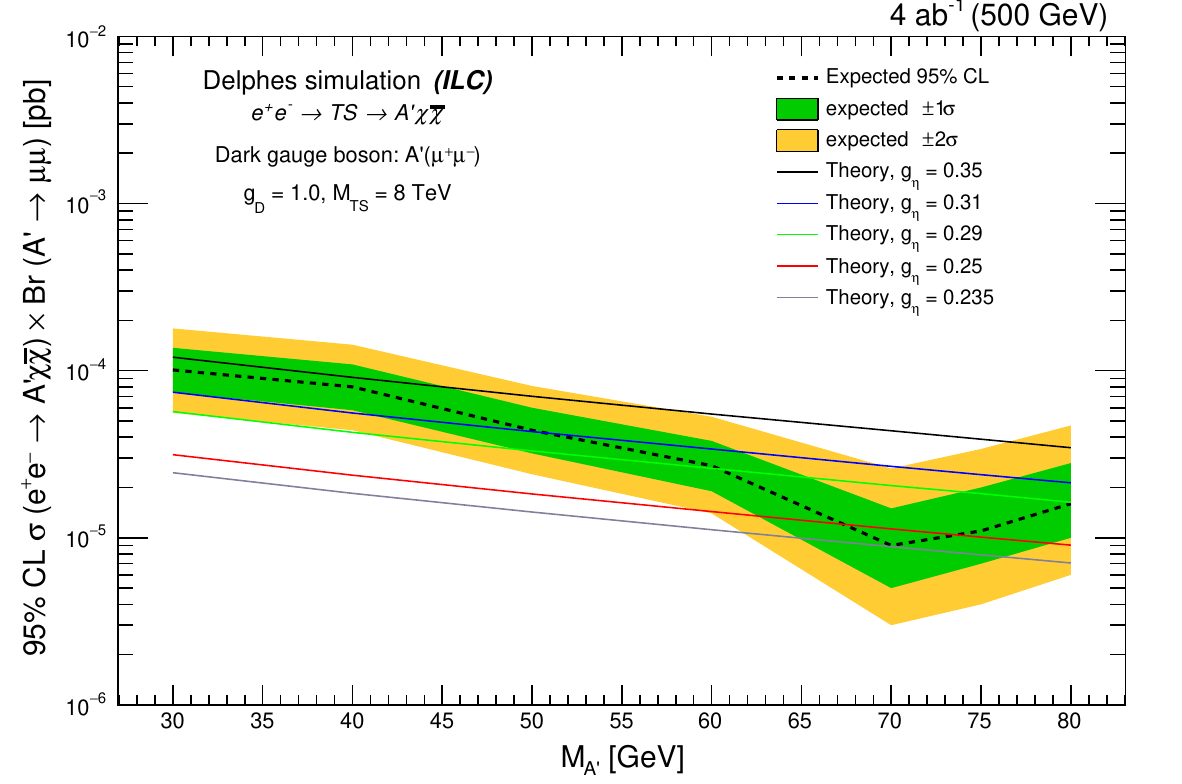}
  \label{limit:7tev}
  }
%\\
%\subfigure[]{
%  \includegraphics[width=70mm]{plots/1Dlimit10000.pdf}
%  \label{limit:10tev}
%}
\caption{95\% C.L. limit on the cross-section times the branching ratio (expected) as a function of the dark gauge boson mass ($M_{A'}$) corresponding to the EC simplified model. 
The solid-colored lines represent the EC model with several coupling constant ($\text{g}_{\eta}$) values, $\text{g}_{D} = 1.0$, and with three values of $M_{TS} =$ 6 TeV \ref{limit:5tev} and 8 TeV \ref{limit:7tev}.}
\label{figure:fig7}
\end{figure}

Figure \ref{figure:fig7} shows the 95\% upper limit on the product of the cross-section and branching ratio for the EC simplified model, focusing on the muonic decay of the A$^{\prime}$. This is based on a coupling constant of $\text{g}_{D} = 1.0$, with $\mathcal{L}_{\mathrm{int}} = 4 \, \text{ab}^{-1}$ at $\sqrt{s} = 500$ GeV. The limits are represented by colored lines for different $\text{g}_{\eta}$ values and masses: $M_{TS} =$ 6 \ref{limit:5tev}, and 8 \ref{limit:7tev}. 

The limits illustrated in Figure \ref{limit:5tev} suggest that A$^{\prime}$ masses ranging from 30 to 80 GeV can be excluded for $\text{g}_{\eta}$ values of 0.30 or higher. For values below 0.175, the ILC lacks the sensitivity to detect the EC simplified model with a torsion field mass of $M_{TS} = 6$ TeV. Similarly, in Figure \ref{limit:7tev}, the same range of A$^{\prime}$ mass can be ruled out for $\text{g}_{\eta}$ values of 0.35 or more. Below 0.235, the ILC lacks the sensitivity to probe the EC simplified model with a torsion-field mass of $M_{TS} = 8$ TeV.
% ========== exclusion limits plot =======================
% ========== exclusion limits plot =======================
%%%%%%%%%%%%% plots step-1 %%%%%%%%%%%%%%%%%%%%%%%%%%%%%%%
%============================================================

\begin{figure} [t!]
\centering
\subfigure[]{\includegraphics[width=80mm]{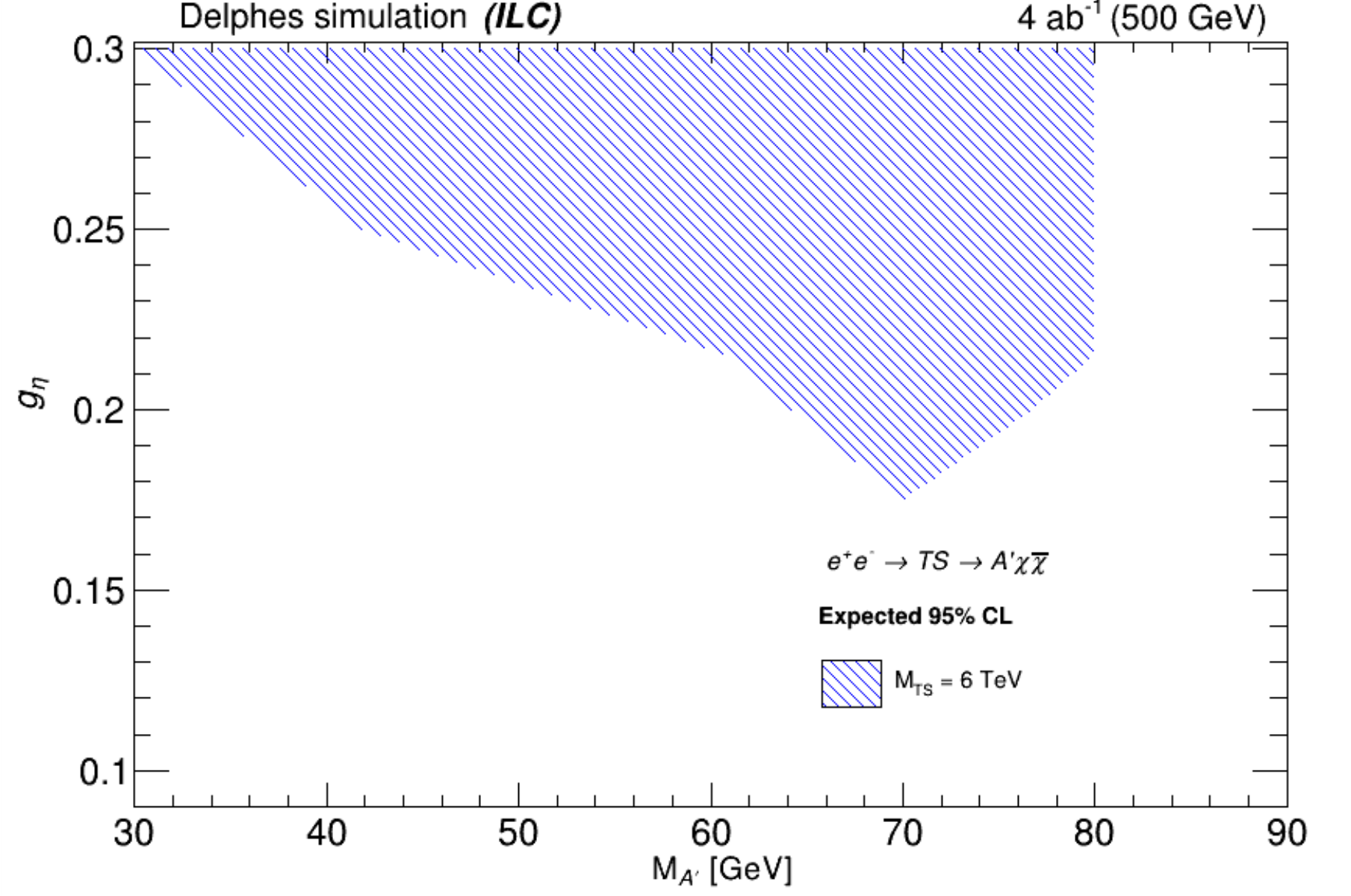}
  \label{limit:2D6000}
  }
%\hspace{0mm}
%\centering
%\hspace{0mm}
\subfigure[]{\includegraphics[width=80mm]{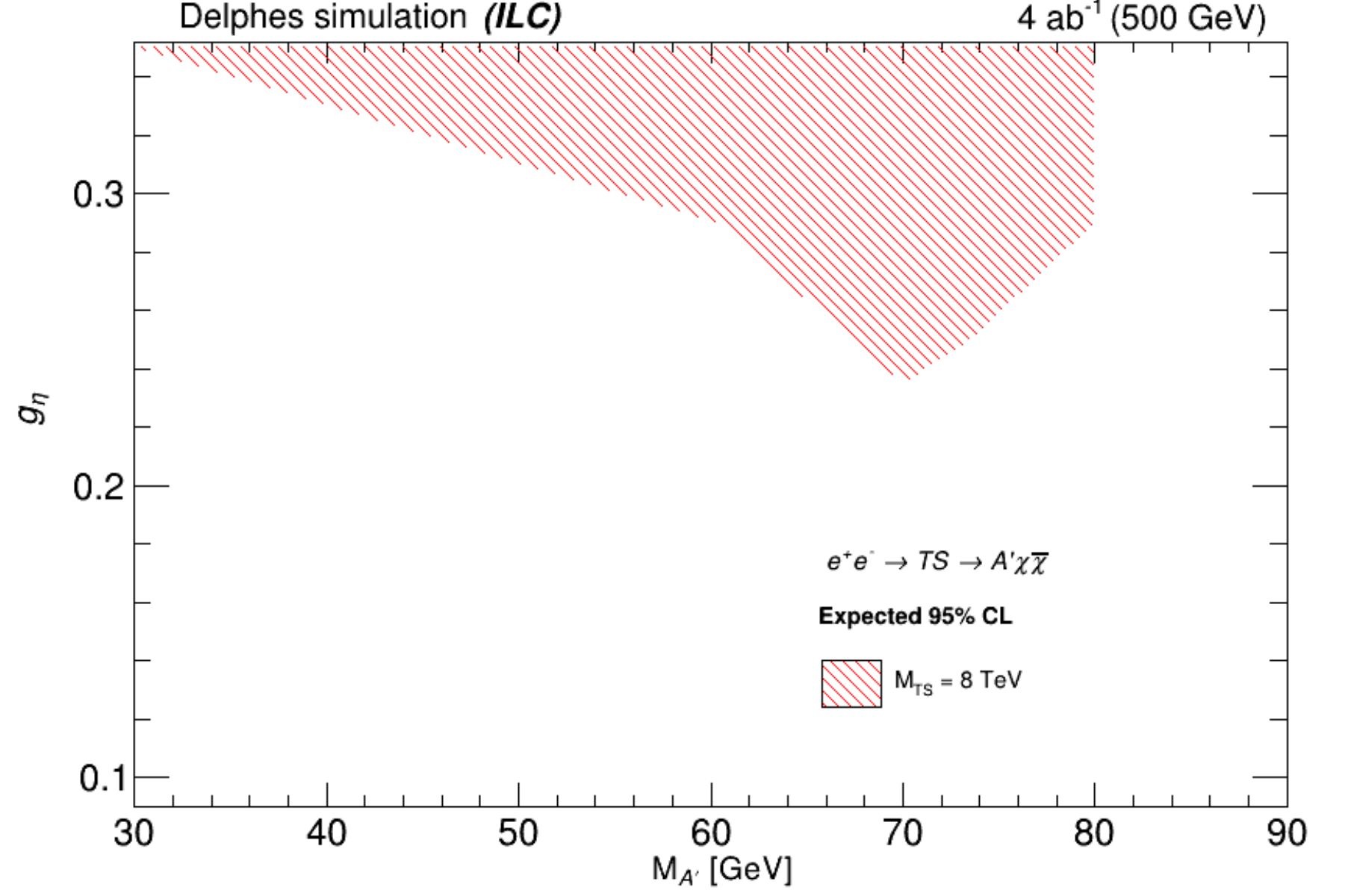}
  \label{limit:2D8000}
  }

%\subfigure[]{
%  \includegraphics[width=70mm]{1Dlimit10000.pdf}
%  \label{limit:2D10000}
%}
\caption{Upper limits at 95\% CL on the expected cross section times the branching ratio for the EC model in the $M_{A^{\prime}}-\text{g}_{\eta}$ plane at $\sqrt{s} = 500$ GeV, $\mathcal{L}_{\mathrm{int}} = 4 \, \text{ab}^{-1}$, and $\text{g}_{D} = 1$. The two contours show the excluded region for $M_{TS} =$ 
6 TeV \ref{limit:2D6000}, and 8 TeV \ref{limit:2D8000}.}
\label{figure:fig8}
\end{figure}

Since the dimuon mass distribution remains unchanged with varying $\text{g}_{\eta}$, only the product of the $A^{\prime}$ production cross section and the branching fraction changes. Therefore, the limits in Figure \ref{figure:fig8} can be rescaled for $\text{g}_{\eta}$ values from 0.175 to 0.30 in \ref{limit:2D6000}, and from 0.235 to 0.35 in \ref{limit:2D8000}. 
The limits obtained in the $M_{A^{\prime}}-\text{g}_{\eta}$ plane are illustrated in Figure \ref{figure:fig8}. The area enclosed by the filled blue contour for $M_{TS} = 6$ TeV and the red contour for $M_{TS} = 8$ TeV is excluded at the 95\% confidence level (CL).

%%%%%%%%%%%%% plots step-1 %%%%%%%%%%%%%%%%%%%%%%%%%%%%%%%
%============================================================

%=================================================
%=================================================
\section{Summary}
\label{section:Summary}
%=================================================
%=================================================
The International Linear Collider (ILC), operating in electron-positron collision mode, stands out as a leading facility for investigating particles that lie beyond the Standard Model (BSM). It plays a crucial role in uncovering unknown particles, including dark matter, dark photons, and additional neutral gauge bosons.

We study torsion field production at the ILC with few-TeV masses within the Einstein-Cartan framework. The torsion field can decay into dark matter pairs, potentially producing light dark neutral gauge bosons ($A^{\prime}$). We analyzed dimuon events with missing energy from simulated electron-positron collisions at the ILC, focusing on a center-of-mass energy of 500 GeV and an integrated luminosity of 4 ab$^{-1}$.

Current bounds and future sensitivity projections in the $M_{A'}$ parameter space from experiments including DUNE, Belle II, LHCb, FASER, SHiP, LDMX, and others are summarized in \cite{experiments-coll}, excluding $A'$ masses between 0.01 and 20 GeV.

Our study focused on analyzing the invariant mass distributions of low-mass dimuon pairs, specifically for events with $20 < M_{\mu^{+}\mu^{-}} < 90$ GeV, an area which could not be covered by the LHCb. 
We utilized Monte Carlo simulation data generated from electron-positron collisions at a center-of-mass energy of $\sqrt{s} = 500$ GeV. These MC datasets include both signal and Standard Model background events. Throughout this analysis, we maintained an electron beam polarization of 80\% and a positron beam polarization of 30\%

This emphasizes the exciting potential to directly explore the presence of a dark gauge boson (A$^{\prime}$) in the Einstein-Cartan portal framework. This approach involves a fermion-torsion coupling parameter of \(\text{g}_{\eta} > 1/8\) and \(\text{g}_{D} = 1.0\), along with torsion field masses (\(M_{TS}\)) exceeding 5 TeV.

We have suggested strong discrimination cuts that fully suppressed the $e^{+}e^{-} \rightarrow \mu^{+}\mu^{-}$ background and significantly reduced diboson contamination from $WW$, $ZZ$, and top quark pairs. This approach allowed us to better distinguish between signal and SM backgrounds, leading to a notable reduction in SM backgrounds while maintaining signal strength for the EC simplified model.

For a signal generated from the EC simplified model with a mass of \( M_{A'} = 50 \) GeV and \(  M_{TS} = 6 \) TeV, exceeding the $5\sigma$ discovery is possible with a coupling constant of \( \text{g}_{\eta} = 0.30 \). 

If the dark gauge boson signals have not been observed at the ILC, we managed to establish upper limits on its mass ($M_{A'}$) at the 95\% confidence level specifically for the charged muonic decay channel of A$^{\prime}$. 
Thus, the limits indicate that A$^{\prime}$ masses from 30 to 80 GeV can be excluded for $\text{g}_{\eta}$ values of 0.30 or higher, while the ILC cannot detect the EC simplified model with a torsion field mass of $M_{TS} = 6$ TeV for $\text{g}_{\eta}$ values below 0.175. 
Similarly, for a torsion field mass of $M_{TS} = 8$ TeV, the same range of A$^{\prime}$ masses can be excluded when $\text{g}_{\eta}$ values reach 0.35 or more, while sensitivity is compromised below 0.235.

The possible results concerning the electron-philic decay scenario of \( A' \) would closely correspond with the findings presented in this study, assuming that the reconstruction efficiencies and resolutions for both electrons and muons are comparable.

%================================================================
%================================================================
\begin{acknowledgments}
The author of this paper wishes to express gratitude to Cao H. Nam, the author of \cite{R1}, for the insightful discussions on the theoretical models and for providing the Universal FeynRules Output (UFO) associated with the model utilized for event generation. Additionally, the Science, Technology, and Innovation Funding Authority (STDF) supported this work under grant number 48289.
\end{acknowledgments}
%\nocite{*}

%========= References ===============================================

\end{document}